\documentclass[onecolumn,letterpaper]{ibmresearchv2}
\usepackage{amsmath,amssymb,amsfonts,amsopn}
\usepackage{booktabs}
\usepackage{braket}
\usepackage{bm}
\usepackage{polyglossia}
\setdefaultlanguage[variant=british]{english}

\usepackage{csquotes}

\usepackage{caption}
\usepackage{graphicx}

\usepackage{subcaption}

\usepackage{multirow}
\usepackage{longtable}

\usepackage{wrapfig}
\usepackage{float}
\usepackage{pdfpages}
\usepackage{xcolor}
\usepackage{siunitx}
\usepackage[toc,page]{appendix}

\usepackage{xcolor}

\usepackage[colorinlistoftodos, textsize=footnotesize]{todonotes}
\usepackage[markup=underlined, authormarkup=brackets]{changes}
\usepackage[numbers]{natbib}
\usepackage{algorithm} 
\usepackage{algorithmic}

\begin{document}

\title{An Efficient Python Implementation of the Truncated Davidson Method for Ground- and Excited-State CI Calculations}

\author[1]{Anna van Elst}
\author[1,2,3]{Doriela Grabocka}
\author[1,3]{Federico Zipoli}
\author[1]{Matteo Manica}

\affiliation{1}{IBM Research}
\affiliation{2}{ETH Z\"urich}
\affiliation{3}{NCCR Catalysis, Switzerland}

\begin{abstract}

The Davidson method is a standard approach for iteratively computing the lowest eigenvalues and eigenvectors of the electronic Hamiltonian in full configuration interaction (FCI), exploiting the diagonal dominance and sparsity of these Hamiltonians to achieve rapid convergence. However, because the FCI determinant space grows combinatorially with system size, conventional Davidson implementations become increasingly limited by the computational cost and memory required to store and operate on the full Hamiltonian. Cotton\cite{cotton2022truncated}  proposed a truncated Davidson method that avoids the large-scale matrix diagonalization at the core of FCI by incrementally expanding a sequence of truncated vectors, approximately doubling their size at each iteration until chemical accuracy is reached. Importantly, the method neither forms nor stores the full Hamiltonian matrix, nor does it require an exact $\sigma$-build (matrix–vector product). Here, we present a self-contained Python implementation of the truncated Davidson method, accelerated and parallelized with Numba, and extend it to excited-state calculations using the classical multi-root generalization. We validate the implementation on 521 molecules with CI dimensions of up to $10^{15}$, comparing ground-state energies with reference PySCF FCI where the full determinant space remains tractable (111 molecules below $10^8$ determinants) and with SHCI calculations, as implemented in DICE, across all 521 molecules. Ground-state energies are within chemical accuracy (1.6mHa) of PySCF for all 111 molecules and of DICE for all 521. The solver is faster than PySCF above roughly $10^6$ determinants, with a speedup that grows with the CI dimension. Compared with DICE, it is faster below $10^9$ determinants, comparable up to about $10^{11}$, and slower at the largest dimensions, where it reaches lower energies. It also offers greater accessibility and flexibility through a pure Python implementation that does not require Linux or a separate binary executable. The multi-root extension computes excited states with convergence behavior closely following that of the PySCF Davidson solver while retaining the computational advantages of the truncated formulation. We also apply the solver to selected configuration interaction spaces generated by SqDRIFT circuits on an IBM quantum processor, where it is faster than PySCF by a median factor of 5.6 over all iterations and 10.2 in the first iteration, at the same accuracy. Together with its advantage over both PySCF and DICE at $10^7-10^8$ determinants, the subspace size commonly  reported in the SQD studies, this makes it well suited as the classical diagonalization step in SQD workflows.

\end{abstract}

\maketitle

\section{\label{sec:intro}Introduction}
The search for a general, accurate, and computationally efficient approach to the quantum many-body problem remains one of the central challenges in electronic structure theory. Methods formulated in a basis of Slater determinants are particularly convenient, but the size of the many-electron Hilbert space grows combinatorially with the number of electrons and orbitals, restricting deterministic full configuration interaction (FCI) calculations to at most $\sim 10^{10}$ determinants on a single node before memory requirements become prohibitive. Developing methods that approach the FCI limit at tractable computational cost therefore remains an active area of research. Several complementary strategies have been developed to address this challenge. Stochastic methods, most notably full configuration interaction quantum Monte Carlo (FCIQMC) \cite{booth2009fermion}, sample the FCI wavefunction directly and can access very large determinant spaces, but are subject to the fermion sign problem. Deterministic variational tensor-network methods, particularly the density matrix renormalization group (DMRG) \cite{white1992density, chan2002highly}, provide a state-of-the-art alternative, although their computational cost can become prohibitive in higher dimensions and for systems with substantial entanglement. More recently, quantum computing approaches have been proposed to extend the accessible Hilbert space further. Sample-based quantum diagonalization (SQD), its Krylov-subspace extension (SKQD), and SqDRIFT \cite{robledo2025chemistry, yu2025quantum, piccinelli2025quantum} use quantum devices to generate physically motivated subspaces of determinants, which are subsequently diagonalized classically. Recent SQD demonstrations diagonalize subspaces up to $10^8$ determinants, drawn from determinant spaces that reach $10^{15}$ \cite{robledo2025chemistry}. Subspaces of $10^7-10^8$ determinants are the size commonly reported in the SQD literature and in this range the solver presented here is faster than both PySCF and DICE (\autoref{fig:davidson-runtime-comparison} and \autoref{fig:dice-comp}) and stores neither the Hamiltonian nor dense trial vectors.  Another important class of approaches is selected configuration interaction with perturbation theory (SCI+PT), which constructs a compact variational wavefunction by iteratively selecting important determinants and estimating the contribution of the remaining correlation energy perturbatively. Methods in this family, including stochastic heat-bath configuration interaction (SHCI) \cite{holmes2016heat, holmes2017excited, sharma2017semistochastic}, have demonstrated near-FCI-quality ground-state energies for challenging strongly correlated systems at a fraction of the computational cost of conventional FCI calculations based on the Davidson method \cite{DAVIDSON197587}.

The truncated Davidson method \cite{cotton2022truncated}, which is the focus of this work, shares the variational character of SHCI while avoiding repeated diagonalization in the full determinant space. Instead, it accelerates the standard Davidson procedure by truncating the expansion vector. Starting from a small initial guess, such as the Hartree–Fock determinant, the method constructs a sequence of increasingly large expansion vectors, with the target size approximately doubling at each iteration. Each expansion vector is then truncated by retaining only its largest coefficients. This truncation avoids the need for a full $\sigma$-vector build, which can become prohibitively expensive for large determinant spaces. The Hamiltonian is diagonalized only within the resulting small, truncated subspace, producing a sequence of variational energies that converges toward the ground-state energy. Reference \cite{cotton2022truncated} demonstrated convergence to chemical accuracy (1.6 mHa) for a range of benchmark molecules in relatively few iterations, typically 10–40, while requiring substantially less memory and computational effort than conventional FCI diagonalization. Despite these promising results, no self-contained Python implementation of the method has, to our knowledge, been reported, and its extension to excited-state calculations has not been described. In this work, we address both of these gaps. Our contributions are:

\begin{itemize}

\item a Python implementation of the truncated Davidson method, accelerated with multithreaded Numba;

\item a generalization to excited-state calculations through a multi-root Davidson formulation;

\item validation of the ground- and excited-state implementations on a benchmark set of 111 molecules with CI dimensions $<10^8$ (the maximum number of molecules based on the CI dimension that could execute successfully), using PySCF Davidson calculations as references for single-root calculations and ARPACK's Lanczos method for multi-root calculations;

\item a benchmark study spanning 521 molecules with CI dimensions of up to $10^{15}$ (the maximum number of molecules based on the CI dimension that could execute successfully), with energies within chemical accuracy of DICE throughout, lower runtimes than DICE below $10^9$ determinants and comparable runtimes up to about $10^{11}$;

\item  a demonstration on selected configuration interaction spaces generated by the SqDRIFT circuits run on IBM quantum hardware, with median speedups of 5.6 times over all iterations and 10.2 times in the first iteration relative to PySCF at the same accuracy.

\end{itemize}

\section{\label{sec:background}Background: The Truncated Davidson Method}
We first review the single-root truncated Davidson procedure introduced by \cite{cotton2022truncated}, and then describe our extensions and implementation choices. We begin by introducing the quantum-chemical concepts needed to formulate the method: the electronic Hamiltonian, its representation in a Slater determinant basis, and the Slater–Condon rules that determine its matrix elements. The central computational problem is to obtain the lowest eigenpairs of the Hamiltonian. The lowest eigenvalue corresponds to the ground-state energy, while higher eigenvalues give the energies of excited states; the associated eigenvectors provide the corresponding many-electron wavefunctions. The electronic Hamiltonian is written in second-quantized form as
$$ \hat{\mathbf{H}}=\sum_{i, a}^n \hat{a}_a^{\dagger} t_{a i} \hat{a}_i+\sum_{i<j, a, b}^n \hat{a}_a^{\dagger} \hat{a}_b^{\dagger} u_{a b i j} \hat{a}_j \hat{a}_i, $$
where $\hat a_p^\dagger$ and $\hat a_p$ are the fermionic creation and annihilation operators for spin-orbital $p$, $t_{ai}$ are the one-electron integrals, and $u_{abij}$ are the antisymmetrized two-electron integrals. This expression defines the matrix elements required to construct the Hamiltonian and, equivalently, to evaluate its action on a vector without explicitly forming the full matrix. A general wavefunction can be expanded in the determinant basis as
$\boldsymbol{\psi}=\sum_I c_I\left|d_I\right\rangle,$
where $|d_I\rangle$ denotes a Slater determinant and $c_I$ its expansion coefficient. Since $\hat{\mathbf{H}}$ contains at most two creation and two annihilation operators, the matrix element $\langle d_{I'}|\hat{\mathbf{H}}|d_I\rangle$ is nonzero only when $|d_{I'}\rangle$ and $|d_I\rangle$ differ by at most a double excitation. This sparsity pattern, together with the corresponding expressions for the nonzero matrix elements, is described by the Slater–Condon rules. Off-diagonal matrix elements between determinants related by single or double excitations are obtained directly from the one- and two-electron integrals, with the appropriate fermionic sign determined by the ordering of the occupied orbitals. Algorithm~\autoref{alg:trunc-davidson} presents the truncated Davidson procedure for computing the lowest eigenpair of $\hat{\mathbf{H}}$ without ever explicitly forming a full $\sigma$-vector. 

\begin{algorithm}[H]
    \caption{Truncated Davidson algorithm from \cite{cotton2022truncated}}
    \label{alg:trunc-davidson}
    \begin{algorithmic}[1]
        \STATE \textbf{Input:} Hamiltonian operator $\hat{\mathbf{H}}$, guess wavefunction $\boldsymbol{\psi}_{\text{init}}$, energy tolerance $\varepsilon$, truncation parameters $\delta_{\min}$, $\delta_{\max}$, initial basis $\mathbf b = \{\boldsymbol{\psi}_{\text{init}} \}$.
        \STATE \textbf{Output:} Converged energy $E_{\text{Ritz}}$ and wavefunction $\boldsymbol{\psi}_{\text{Ritz}}$
        \STATE $\mathbf{b}_1 \leftarrow \boldsymbol{\psi}_{\text{init}}$ \texttt{\color{gray} \quad$\triangleright$ first basis/expansion vector}
        \FOR{$n = 1, 2, 3, \ldots$}
            \STATE Subspace matrix $\mathbf{H}$: $H_{ij} \leftarrow \mathbf{b}_i \cdot \hat{\mathbf{H}}\mathbf{b}_j,\; \forall i,j \le n$ 
            \STATE Overlap matrix $\mathbf{S}$: $S_{ij} \leftarrow \mathbf{b}_i \cdot \mathbf{b}_j,\; \forall i,j \le n$
            \STATE Solve generalized eigenproblem $\mathbf{Hc} = E_{\text{Ritz}}\mathbf{Sc}$ for lowest eigenpair $(E_{\text{Ritz}}, \mathbf{c})$
            \STATE Compute Ritz vector: $\boldsymbol{\psi}_{\text{Ritz}} \leftarrow \sum_{i=1}^{n} c_i \mathbf{b}_i$
            \IF{$n > 1$ \textbf{and} $|E_{\text{save}} - E_{\text{Ritz}}| < \varepsilon$}
                \STATE \textbf{return} $E_{\text{Ritz}}, \boldsymbol{\psi}_{\text{Ritz}}$ \texttt{ \color{gray}\quad$\triangleright$ converged}
            \ELSE
                \STATE $E_{\text{save}} \leftarrow E_{\text{Ritz}}$ \texttt{\color{gray} \quad$\triangleright$ save for next iteration}
                \STATE {\color{gray}\textit{ $\triangleright$  Steps to compute the next basis vector}}
                \STATE $T \leftarrow 2 \times \text{SIZEOF}(\mathbf{b}_n)$ \texttt{ \color{gray} \quad$\triangleright$ truncation target size}
                \STATE $\delta \leftarrow 1/T \in [\delta_{\min}, \delta_{\max}]$ \texttt{\color{gray} \quad$\triangleright$ truncation threshold}
                \STATE $\mathbf{r} \leftarrow \textsc{TruncPCR}(\hat{\mathbf{H}}, \boldsymbol{\psi}_{\text{Ritz}}, E_{\text{Ritz}}, \delta)$ \texttt{\quad $\triangleright$ Alg.2}
                \STATE Further truncate $\mathbf{r}$ to target size $T$
                \STATE Normalize: $\mathbf{r} \leftarrow \mathbf{r} / \sqrt{\mathbf{r} \cdot \mathbf{r}}$
                \STATE Update the basis: $\{\mathbf{b}_i\} \leftarrow \mathbf{r} \cup \{\mathbf{b}_i\}$
            \ENDIF
        \ENDFOR
    \end{algorithmic}
\end{algorithm}

The diagonal of the Hamiltonian is particularly simple and defines the operator
$$ \hat{\mathbf{D}} \equiv \sum_i t_{i i} \hat{n}_i+\sum_{i<j} u_{i j i j} \hat{n}_i \hat{n}_j, \quad \hat n_i \equiv \hat{a}_i^{\dagger} \hat{a}_i, $$
such that $\hat{\mathbf{D}}|d_I\rangle = H_{II}|d_I\rangle$ where $H_{II} = \langle d_I|\hat{\mathbf{H}}|d_I\rangle$ is the sum of the one-electron contributions $t_{ii}$ and the two-electron Coulomb/exchange contributions $u_{ijij}$ over the spin-orbitals occupied in $|d_I\rangle$. In practice, the diagonal energy of a given determinant can be obtained efficiently by updating the energy of a reference determinant, rather than recomputing all contributions from scratch. Starting from an initial guess $\boldsymbol{\psi}_{\text{init}}$, typically the Hartree–Fock determinant, the method constructs an expanding subspace spanned by basis vectors ${\mathbf{b}_i}$. At each iteration, a generalized eigenvalue problem is solved within this subspace to obtain a Ritz value and its corresponding Ritz vector. Convergence is assessed by comparing successive Ritz energies against a predefined tolerance $\varepsilon$ (e.g., $10^{-4}$). If convergence has not been reached, a new expansion vector is generated in two stages. 

First, an aggressively truncated preconditioned residual (PCR) is computed, following Algorithm~\autoref{alg:calc-trunc-pcr}. Second, this residual vector truncated further to a target size $T$, which grows by a fixed factor (here, 2) relative to the size of the previous basis vector. This doubling schedule lets each iteration explore a subspace twice the size of the previous one, driving monotonic convergence toward the exact eigenvalue while keeping working vectors far smaller than the full determinant space. For each determinant $|d_I\rangle$ in $\boldsymbol{\psi}$, the truncated preconditioned residual coefficients are computed by enumerating its connected determinants under single and double excitations, using diagonal coefficients computed on-the-fly. A contribution is added to $\mathbf{r}$ only once its preconditioned coefficient magnitude exceeds $\delta$, so the full, dense $\sigma$-vector is never materialized.

\begin{algorithm}[H]
    \caption{\textsc{TruncPCR}: Calculation of the Truncated Preconditioned Residual}
    \label{alg:calc-trunc-pcr}
    \begin{algorithmic}[1]
        \STATE \textbf{Input:} Hamiltonian operator $\hat{\mathbf{H}}$, wavefunction $\boldsymbol{\psi}$, energy $E$, threshold $\delta$
        \STATE \textbf{Output:} Preconditioned residual vector $\mathbf{r}$
        \STATE $\mathbf{r} \leftarrow \boldsymbol{\psi}$ \texttt{\color{gray}\quad$\triangleright$  diagonal term, from $\hat{\mathbf{H}} = \hat{\mathbf{D}}$}
        \FOR{$c_I, |d_I\rangle$ from $\boldsymbol{\psi} = \sum_I c_I |d_I\rangle$}
            \STATE \textit{\color{gray}$\triangleright$ Loop over single excitations}
            \FOR{orbital $i$ occupied, $a$ unoccupied in $|d_I\rangle$}
                        \STATE $|d_{I'}\rangle \leftarrow |d_I\binom{a}{i}\rangle$ \texttt{\color{gray}\quad$\triangleright$ electron moved: $i {\to} a$}
                \STATE $c_{I'} \leftarrow \langle d_{I'}|\hat{\mathbf{H}}|d_I\rangle \times c_I$
                \STATE $c_{I'} \leftarrow c_{I'} / (E_{d_{I'}} - E)$ \text{with} $E_{d_{I'}}|d_{I'}\rangle = \hat{\mathbf{D}}|d_{I'}\rangle$
                \IF{$|c_{I'}| > \delta$}
                    \STATE $\mathbf{r} \leftarrow \mathbf{r} + c_{I'} |d_{I'}\rangle$ \texttt{\color{gray}\quad$\triangleright$ avoids full $\sigma$ formation}
                \ENDIF
            \ENDFOR
            \STATE \textit{\color{gray}$\triangleright$ Loop over double excitations}
            \FOR{orbitals $i, j$ occupied in $|d_I\rangle$, $i < j$}
                \FOR{orbitals $a, b$ unoccupied in $|d_I\rangle$, $a \neq b$, sorted by $|u_{abij}|$ descending}
                    \STATE $|d_{I'}\rangle \leftarrow |d_I\binom{ab}{ij}\rangle$ \texttt{\color{gray}$\triangleright$ 2 electrons moved: $ij {\to} ab$}
                    \STATE $c_{I'} \leftarrow \langle d_{I'}|\hat{\mathbf{H}}|d_I\rangle \times c_I \propto u_{abij}\, c_I$
                    \IF{$|c_{I'}| < \delta$}
                        \STATE \textbf{break} \texttt{\color{gray}\quad$\triangleright$ remaining $(a,b)$ pairs also fall below $\delta$, since sorted}
                    \ENDIF
                    \STATE $c_{I'} \leftarrow c_{I'} / (E_{d_{I'}} - E)$ \text{with} $E_{d_{I'}}|d_{I'}\rangle = \hat{\mathbf{D}}|d_{I'}\rangle$
                    \IF{$|c_{I'}| > \delta$}
                        \STATE $\mathbf{r} \leftarrow \mathbf{r} + c_{I'} |d_{I'}\rangle$ \texttt{\color{gray}\quad$\triangleright$ avoids full $\sigma$ formation}
                    \ENDIF
                \ENDFOR
            \ENDFOR
        \ENDFOR
        \STATE \textbf{return} $\mathbf{r}$
    \end{algorithmic}
\end{algorithm}

The dominant cost lies in the double-excitation loop, whose inner loop over unoccupied orbital pairs $(a,b)$ is terminated early as soon as the unpreconditioned coefficient falls below $\delta$. This is made possible by pre-sorting the two-electron integrals $\{u_{abij}\}$ by magnitude within each $(i,j)$ group. Moreover, because the basis vectors $\{\mathbf{b}_i\}$ are not explicitly orthogonalized against one another, the subspace overlap matrix $\mathbf{S}$ must also be tracked at each iteration, and the eigenproblem is solved in its generalized form, $\mathbf{Hc} = E_{\text{Ritz}}\mathbf{Sc}$, rather than the standard form. Throughout the calculation, all vector quantities are stored and manipulated in sparse form. 
\section{\label{sec:implementation} Implementation Details}
We next describe the implementation of our truncated Davidson solver, developed in Python and accelerated through multithreading with Numba. The implementation is publicly available at: \url{https://github.com/IBM/sci-solvers}~\cite{golts_eigensolvers_2026}.
\subsection{Single-Root Truncated Davidson}

Our implementation is written in Python, with the performance-critical kernels JIT-compiled using Numba, and closely follows Algorithm~\ref{alg:trunc-davidson}. A calculation requires two inputs: an FCIDUMP file containing the one- and two-electron integrals, which can be generated and read with PySCF, and a list of bitstrings defining the selected determinant space (e.g.\ from sample-based quantum diagonalization or a selected-CI procedure), given as separate $\alpha$ and $\beta$ strings. The solver is initialized with a single basis vector of size 1 (here, the Hartree--Fock determinant) from which the subspace energy matrix $\mathbf{H}$ and overlap matrix $\mathbf{S}$ are built. At each iteration, given the current basis $\{\mathbf{b}_i\}$ and the corresponding $\mathbf{H}$ and $\mathbf{S}$, we solve the generalized eigenvalue problem $\mathbf{Hc} = E_{\text{Ritz}}\mathbf{Sc}$ for the lowest eigenpair, and project the coefficient vector $\mathbf{c}$ onto the basis to obtain the Ritz vector $\boldsymbol{\psi}_{\text{Ritz}} = \sum_i c_i \mathbf{b}_i$. If $|E_{\text{Ritz}} - E_{\text{save}}| < \varepsilon$, the solver has converged and returns $(E_{\text{Ritz}}, \boldsymbol\psi_{\text{Ritz}})$; otherwise, a new basis vector is constructed as follows. The target truncation size is set to $T = \lceil \eta \cdot |\mathbf{b}_n| \rceil$, where $\eta$ is the growth factor and $|\mathbf{b}_n|$ the size of the previous expansion vector. We set the truncation threshold to $\delta = \text{clip}(\alpha/T,\ \delta_{\min},\ \delta_{\max})$ with $\alpha = 0.1$, which is more conservative and performed well in our ablation (Figure \ref{fig:delta-ablation}), in contrast to the original choice of $\alpha = 1$ in \cite{cotton2022truncated}. The preconditioned residual is then computed at this threshold (Algorithm~\ref{alg:calc-trunc-pcr}), truncated to the target size $T$, and stored as a compact sparse vector before being normalized. The resulting vector $\mathbf{b}_{n+1}$ is appended to the basis, and $\mathbf{H}$ and $\mathbf{S}$ are updated incrementally rather than recomputed from scratch: the new row and column of $\mathbf{H}$ are obtained by evaluating $\langle \mathbf{b}_{n+1}|\mathbf{\hat H}|\mathbf{b}_i\rangle$ against every existing basis vector $\mathbf{b}_i$, and likewise the new row and column of $\mathbf{S}$ are obtained from the overlaps $\langle \mathbf{b}_{n+1}|\mathbf{b}_i\rangle$. Previously computed entries of $\mathbf{H}$ and $\mathbf{S}$ are left untouched. In addition, our implementation supports subspace restarting for memory-constrained calculations. Upon convergence, the solver returns the ground-state energy $E_{\text{Ritz}}$ and the ground-state vector $\boldsymbol{\psi}_{\text{Ritz}}$ as a sparse array of determinants and coefficients; on request, it also returns the orbital occupations and the one- and two-particle reduced density matrices. 

\subsection{Generalized Eigenvalue Problem}
\label{sec:canonical-orth}

At each iteration, we solve the generalized eigenvalue problem $\mathbf{Hc} = E_{\text{Ritz}}\mathbf{Sc}$, where $\mathbf{H}$ and $\mathbf{S}$ are symmetric $n\times n$ matrices. Because the basis vectors are not explicitly orthogonalized, near-linear dependence can develop as the subspace grows, causing the overlap matrix $\mathbf{S}$ to become ill-conditioned or singular. We therefore transform the generalized eigenvalue problem into an ordinary eigenvalue problem using Löwdin canonical orthogonalization \cite{lowdin1950non}. Specifically, we seek a transformation $\mathbf{X}$ satisfying $\mathbf{X}^T\mathbf{S}\mathbf{X} = \mathbf{I}$. Substituting $\mathbf{c} = \mathbf{X}\mathbf{y}$ and left-multiplying by $\mathbf{X}^T$ gives $\mathbf{H}'\mathbf{y} = E\mathbf{y}$ with $\mathbf{H}' = \mathbf{X}^T\mathbf{H}\mathbf{X}$, reducing the problem to a standard symmetric eigenvalue problem with the same eigenvalues. The corresponding generalized eigenvectors are recovered as $\mathbf{c} = \mathbf{X}\mathbf{y}$. We construct $\mathbf{X}$ from the eigendecomposition of the overlap matrix $\mathbf{S} = \mathbf{U}\mathbf{w}\mathbf{U}^T$. To remove near-linear dependencies, we retain only the $k\leq n$ eigenpairs satisfying $w_i > \varepsilon\, w_{\max}$. In our implementation, we use $\varepsilon=10^{-7}$. Writing $\mathbf{U}_k$, $\mathbf{w}_k$ for the retained eigenvectors and eigenvalues, we set $\mathbf{X} = \mathbf{U}_k\, \mathbf{w}_k^{-1/2}$; using $\mathbf{U}_k^T\mathbf{U}_k=\mathbf{I}_k$ and $\mathbf{U}_k^T\mathbf{U}_{\bar k}=\mathbf{0}$, this satisfies $\mathbf{X}^T\mathbf{S}\mathbf{X}=\mathbf{I}_k$ exactly, as required. In our implementation, each generalized eigenvalue problem is therefore solved in four steps: (1) diagonalize $\mathbf{S}$ and truncate to $(\mathbf{U}_k,\mathbf{w}_k)$ via cutoff $\varepsilon$; (2) form $\mathbf{X}=\mathbf{U}_k\mathbf{w}_k^{-1/2}$ and the reduced Hamiltonian $\mathbf{H}'=\mathbf{X}^T\mathbf{H}\mathbf{X}$; (3) diagonalize $\mathbf{H}'\mathbf{y}_i=E_i\mathbf{y}_i$; (4) recover $\mathbf{c}_i = \mathbf{X}\mathbf{y}_i$.

\subsection{Diagonal Coefficients}
\label{sec:diagonal-coeffs}

Because the diagonal enters the preconditioner at every iteration, its evaluation must be inexpensive. We therefore provide two strategies, chosen according to the size of the active space.
For a determinant $|D_i\rangle$ with $N_\alpha$ spin-up and $N_\beta$ spin-down occupied spatial orbitals, the diagonal matrix element $H_{ii}=\langle D_i|\mathbf {\hat H}|D_i\rangle$ reduces, via the Slater-Condon rules, to a sum of one-electron and same/opposite-spin two-electron contributions,
\begin{align*}
H_{ii} &= \sum_{p\in\alpha}h_{pp}+\sum_{p\in\beta}h_{pp} +\frac12\sum_{p,q\in\alpha}\left(J_{pq} - K_{pq}\right)\\
&+\frac12\sum_{p,q\in\beta}\left(J_{pq}-K_{pq}\right)+\sum_{p\in\alpha,\,q\in\beta}J_{pq},
\end{align*}
where $h_{pp}$, $J_{pq}=(pp|qq)$, and $K_{pq}=(pq|qp)$ are the one-electron, Coulomb, and exchange integrals. Our implementation supports two strategies for obtaining the diagonal operator $\hat D$, selected by a \texttt{precomputed\_diag} flag (defaulting to \texttt{True} for active spaces with $\texttt{norb} \le 18$, and \texttt{False} otherwise). In the \emph{precomputed} mode, the full diagonal is materialized once, up front, as a dense array of length $n_\alpha n_\beta$ (via PySCF's \texttt{selected\_ci.make\_hdiag} for a selected determinant space, or \texttt{direct\_spin1.make\_hdiag} for the full FCI space), after which every $H_{ii}$ lookup is $\mathcal{O}(1)$. This is efficient for small-to-moderate active spaces but becomes memory-prohibitive as $n_\alpha n_\beta$ grows. In the \emph{on-the-fly} mode, used for larger active spaces, only the $\mathcal{O}(n^2)$ diagonal integral tables $h_{pp}$, $J_{pq}$, $K_{pq}$ are precomputed (via a one-time $\mathcal{O}(n^4)$ einsum contraction of the full two-electron tensor); individual $H_{ii}$ values are then evaluated on demand, directly from a determinant's occupation bitmask, by summing over its occupied orbitals against these tables. Batches of newly encountered determinants are evaluated together, in parallel across CPU threads, via Numba \texttt{prange} (~\autoref{sec:multithreading}).

Rather than evaluating $H_{ii}$ for every newly encountered determinant from scratch, we further accelerate the on-the-fly path by computing it as an $\mathcal{O}(1)$ update relative to a reference determinant's diagonal energy, exploiting the fact that determinants reached in the residual construction (Algorithm~\ref{alg:calc-trunc-pcr}) differ from their parent by only one or two occupied orbitals. For a reference determinant with occupied orbitals $\{i\}$, define the per-orbital rank-update quantities
$$
S^\sigma_p = \sum_{k \in \text{occ}_\sigma} \left(J_{pk}-K_{pk}\right), \qquad T^\sigma_p = \sum_{k \in \text{occ}_{\bar\sigma}} J_{pk},
$$
for each spin channel $\sigma\in\{\alpha,\beta\}$ and every orbital $p$, where $\text{occ}_\sigma$ denotes the orbitals occupied with spin $\sigma$ in the reference and $\bar\sigma$ its opposite. These arrays cost $\mathcal{O}(n\cdot N)$ to build once per reference determinant, using only the precomputed diagonal integral tables $J_{pq}$, $K_{pq}$. Given $S^\sigma$ and $T^\sigma$, the diagonal energy change for a single excitation $i\to a$ is then
$$
\Delta H_{ii} = \big(h_{aa}-h_{ii}\big) + \big(S^\sigma_a - S^\sigma_i - (J_{ai}-K_{ai})\big) + \big(T^\sigma_a - T^\sigma_i\big),
$$
and, analogously, the change for a same-spin double excitation $i,j\to a,b$ is
\begin{align*}
\Delta H_{ii} &= \big(h_{aa}+h_{bb}{-}h_{ii}{-}h_{jj}\big) + \big(S^\sigma_a+S^\sigma_b{-}S^\sigma_i{-}S^\sigma_j\big) \\
&{-} \big(J_{ai}{-}K_{ai}\big) {-} \big(J_{aj}{-}K_{aj}\big) {-} \big(J_{bi}{-}K_{bi}\big) {-} \big(J_{bj}{-}K_{bj}\big) \\
&+ \big(J_{ab}{-}K_{ab}\big) + \big(J_{ij}{-}K_{ij}\big) + \big(T^\sigma_a+T^\sigma_b{-}T^\sigma_i{-}T^\sigma_j\big),
\end{align*}
with the corresponding opposite-spin double excitation handled by an analogous, slightly simpler expression. Each such update costs only $O(1)$ (single excitation) or $\mathcal{O}(1)$ per pair (double excitation), compared to the $\mathcal{O}(N)$ to $\mathcal{O}(N^2)$ cost of evaluating $H_{ii}$ from scratch. This is what makes on-the-fly diagonal evaluation practical for the large numbers of candidate determinants generated at each Davidson iteration.

\subsection{Construction of the Subspace Hamiltonian}

At each Davidson iteration, adding a new basis vector requires updating the subspace Hamiltonian by computing the corresponding row and column. Rather than constructing the full CI Hamiltonian, we evaluate these matrix elements directly in the determinant representation. Given basis vectors $\mathbf b_i = \sum_{I} c_I^{(i)} \lvert D_I \rangle$ expanded in the determinant basis, the entry corresponding to the newly added vector $b_n$ is
\begin{align*}
\big(\mathbf H_{\text{sub}}\big)_{i,\,n}
  &= \langle b_i \rvert \hat{\mathbf  H} \lvert b_{n} \rangle
  = \sum_{I \,\in\, b_i}\;\sum_{J \,\in\, b_{n}}
        c_I^{(i)}\, c_J^{(n)}\, H_{IJ}, \\
\text{where }H_{IJ} &= \langle D_I \rvert \hat{\mathbf  H} \lvert D_J \rangle.
\end{align*}
Because $H_{IJ}$ vanishes unless $D_I$ and $D_J$ differ by at most a double excitation, the Slater-Condon rules give a closed form for each case: the diagonal element $H_{JJ} = \sum_{p \in J} h_{pp} + \tfrac{1}{2}\sum_{p,q \in J}\big[(pp|qq) - \delta_{\sigma_p \sigma_q}(pq|qp)\big]$; a single excitation $p \to r$ contributes $H_{IJ} = \mathrm{sign}(J{\to}I)\big[h_{pr} + \sum_{q \neq p} \big((pr|qq) - \delta_{\sigma_p \sigma_q}(pq|rq)\big)\big]$; a same-spin double excitation $p,q \to r,s$ gives $H_{IJ} = \mathrm{sign}(J{\to}I)\big[(pr|qs) - (ps|qr)\big]$; and an opposite-spin double excitation gives $H_{IJ} = \mathrm{sign}(J{\to}I)\,(pr|qs)$, with all other connections identically zero. Rather than forming $H_{IJ}$ for every determinant pair explicitly, the new column is assembled by iterating over each determinant $J$ in the new vector $b_n$, generating its connected determinants $I$ through the four cases above, and accumulating $c_I^{(i)} c_J^{(n)} H_{IJ}$ directly into column $n$ for every basis vector $i$ in which $I$ has nonzero weight. In this way, the full CI Hamiltonian is never formed; only determinant pairs that are connected by the Hamiltonian and represented in the current subspace are evaluated.

\subsection{Data Structures for Sparse Vectors}

We use two complementary sparse representations, chosen according to the operations performed at each stage of the algorithm. Because the determinant space can contain billions of determinants, storing vectors densely is impractical. Instead, each vector is represented by its nonzero indices and corresponding values. Residual vectors are accumulated in a hash table, which allows efficient insertion of entries as they are generated, and are then converted to a compact, sorted representation for storage and linear-algebra operations.

\textbf{Compact representation.} Once finalized, each basis vector is stored as two sorted dense arrays containing its nonzero indices and corresponding values: an \texttt{int64} array of indices (\texttt{idx}) and a \texttt{float64} array of values (\texttt{val}). Keeping the entries sorted by index enables efficient dot products using a two-pointer merge: the pointers are advanced according to the relative values of the indices, and products are accumulated only when the indices match. This requires $\mathcal{O}(n+m)$ operations in the number of nonzero entries of the two vectors \cite{cotton2022truncated}. The same representation is used for truncation. Given a target size $T$, the $T$ largest-magnitude entries are identified using \texttt{np.partition}, which has expected $\mathcal{O}(n)$ complexity, and only the retained entries are then sorted by index.

\textbf{Hash-table representation.} The preconditioned residual has different computational requirements: its entries are generated incrementally, with determinant indices that are not known in advance and may appear in arbitrary order. A compact sorted representation would therefore make insertion and accumulation inefficient. We instead use an open-addressing hash table with linear probing, keyed directly by determinant index. The table is maintained at a load factor below $0.5$, providing average-case $\mathcal{O}(1)$ lookup and insertion. Slots are located using a Fibonacci multiplicative hash of the determinant index. Because the size of the residual is not known in advance, the table is dynamically resized by doubling its capacity and rehashing existing entries whenever the load factor would exceed $0.5$. This allows residuals of arbitrary size to be accumulated without requiring an initial estimate of their sparsity. In practice, we find this approach substantially faster for this workload than Numba's built-in typed dictionaries. Once the residual has been fully accumulated, it is converted to the compact, sorted representation.

\subsection{Multithreading via Numba}
\label{sec:multithreading}

The two main computational costs at each iteration are updating the new column of the subspace Hamiltonian and constructing the truncated preconditioned residual. Both operations require iterating over determinants and generating contributions from their connected determinants through single and double excitations. These contributions can be computed independently for each determinant, making both operations well suited to shared-memory parallelism. We therefore use Numba's \texttt{prange} to distribute the work across multiple CPU threads. The determinant indices in the driving vector are divided into contiguous chunks, with each thread processing its assigned subset independently. Each thread writes to a private accumulator: a private row of the output column for the Hamiltonian update or a private hash table for the residual construction. After all threads have completed, the private accumulators are combined through a short serial reduction to produce the final result.

\subsection{Multi-Root Extension for Excited States}
\label{sec:multi-root}

The extension to multiple roots follows the same iterative structure as Algorithm~\ref{alg:trunc-davidson}, but simultaneously targets multiple eigenpairs rather than a single root. Specifically, the solver tracks $k_{\text{total}} = k + k_{\text{buffer}}$: the $k$ requested roots, together with a small number of additional buffer roots. Including these buffer roots provides a larger subspace in which to resolve near-degenerate states and improves the convergence of the requested roots. The final result consists of the $k$ lowest-energy eigenpairs selected from the full set of $k_{\text{total}}$ converged roots. The solver is initialized with $k_{\text{total}}$ basis vectors, for example, the unit vectors corresponding to the $k_{\text{total}}$ determinants with the lowest diagonal energies. At each iteration, the generalized eigenvalue problem is solved for all $k_{\text{total}}$ lowest eigenpairs via the same canonical-orthogonalization procedure (~\autoref{sec:canonical-orth}). A preconditioned residual is then constructed and truncated independently for each root that has not yet converged. Each root maintains its own truncation target $T_r$ and threshold $\delta_r$, allowing the expansion of each state to proceed independently. For the energy shift in the preconditioner, we use the current energy estimate of the root, which we find provides rapid convergence in the Davidson method. For further discussion and an ablation study of the energy-shift choice, see ~\autoref{app:energy-shift}.

Because the ordering of eigenpairs returned by the generalized eigensolver can change between iterations, the newly computed Ritz vectors are reordered to maintain consistent root identities. Following the approach used in PySCF's Davidson solver, we compute the overlaps between every pair of new and previous Ritz vectors and determine the assignment that maximizes the total squared overlap using the Hungarian algorithm. This root tracking ensures that each state can be followed consistently across iterations and that convergence is assessed for the same physical root. Convergence is assessed independently for each root by requiring the change in its Ritz energy between successive iterations to fall below a tolerance $\varepsilon$. By default, the solver requires all $k_{\text{total}}$ tracked roots, including the buffer roots, to converge before terminating. This prevents the requested roots from being returned while they remain coupled to an under-converged neighboring state.

\section{\label{sec:experiments}Empirical Comparison with PySCF and Ablation Studies}

We evaluate our method on a dataset of 111 Hamiltonians with CI dimensions ranging from approximately $6\times 10^4$ to $7\times 10^7$. Each Hamiltonian is represented by an FCIDUMP file containing the corresponding one- and two-electron integrals. This dataset is a subset of a larger collection of 760 Hamiltonians\cite{schuhmacher_molecular_2026}. Details on FCIDUMP generation and active-space selection are provided in ~\autoref{app:dataset}. We restrict the CI dimension to below $10^8$ to keep the calculations tractable with the standard PySCF Davidson implementation, whose runtime becomes prohibitive for larger CI spaces. These molecules share two properties that make them well suited to Davidson-based solvers: their ground states are dominated by the Hartree--Fock (HF) reference and their Hamiltonians are diagonally dominant. We compare two solvers: PySCF's Davidson implementation and our truncated Davidson implementation. Unless otherwise specified, both solvers use \texttt{tol=1e-4} and \texttt{maxiter=100}, and truncated Davidson uses the default configuration \texttt{delta\_max=1e-3}, \texttt{delta\_min=1e-7}, \texttt{growth\_factor=2.0}, \texttt{delta=0.1/T}, and \texttt{precomputed\_diag=True}. All experiments were performed on an Apple M4 Max (16 cores) using a multi-threaded PySCF build installed via conda-forge. We evaluate the truncated Davidson method in four steps. First, we compare the runtime and ground-state energy accuracy of the truncated and standard PySCF Davidson solvers. We then study the effects of the truncation threshold and, separately, of the growth factor on runtime and energy accuracy. Finally, we extend the comparison to multiple excited states, using ARPACK as an independent reference for assessing energy accuracy.

\subsection{Runtime Comparison}
\label{sec:runtime-comparison}

\begin{figure}[H]
    \centering
    \includegraphics[width=0.5\linewidth]{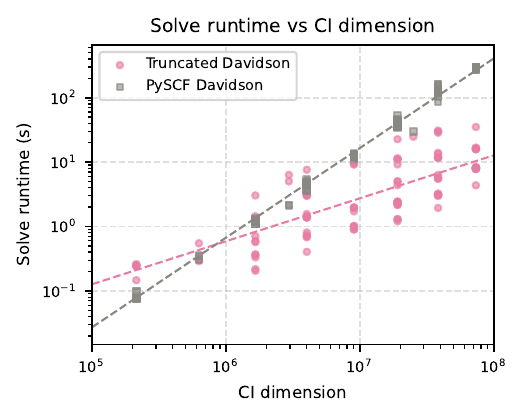}
    \caption{Solve runtime as a function of CI dimension for the ground-state energy, comparing the truncated Davidson and PySCF Davidson implementations. Dashed lines indicate power-law fits to the observed scaling trends. Truncated Davidson provides a substantial speedup over PySCF Davidson for CI dimensions above $10^7$.}
    \label{fig:davidson-runtime-comparison}
\end{figure}

~\autoref{fig:davidson-runtime-comparison} shows the solve time as a function of CI dimension for both solvers. Truncated Davidson is robust across the full dataset, maintaining energies well within chemical accuracy of the PySCF reference while providing substantial speedups for CI dimensions above $10^7$, reaching about an order of magnitude at the largest dimensions in the set ($\approx 7 \times 10^7$). For smaller systems (CI dimension $<10^6$), PySCF is slightly faster, as expected: its matrix-vector product uses a specialized dense-vector factorization that is more efficient at small scales. We did not benchmark systems with CI dimension $>10^8$, as PySCF becomes prohibitively slow in this regime. Nevertheless, the observed trend suggests that the advantage of truncated Davidson would only grow further at that scale.

\subsection{Ablation on the Truncation Threshold}
\label{sec:ablation}

\begin{figure}[H]
    \centering
    \includegraphics[width=0.5\linewidth]{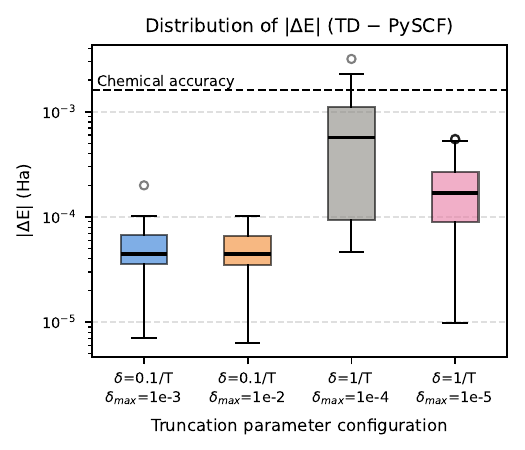}
    \caption{Distribution of absolute energy errors $|\Delta E|$ relative to PySCF reference energies for different truncation threshold configurations. The conservative choice $\delta=0.1/T$ remains within chemical accuracy across the tested values of $\delta_{\max}$, whereas the more aggressive choice $\delta=1/T$ is more sensitive, with $\delta_{\max}=10^{-4}$ producing errors that approach or exceed chemical accuracy. Reducing $\delta_{\max}$ to $10^{-5}$ improves accuracy but does not eliminate this sensitivity.}
    \label{fig:delta-ablation}
\end{figure}

We next study the sensitivity of energy accuracy to the truncation threshold rule $\delta$ and its bound $\delta_{\max}$ (~\autoref{fig:delta-ablation}). 

The conservative rule $\delta=0.1/T$ is robust to the choice of $\delta_{\max}$, remaining well within chemical accuracy across the dataset for both $\delta_{\max}=10^{-3}$ and $\delta_{\max}=10^{-2}$. The more aggressive rule $\delta=1/T$ is substantially more sensitive: at $\delta_{\max}=10^{-4}$ it occasionally loses precision, with a median error exceeding $10^{-4}$~Ha and outliers above chemical accuracy; tightening to $\delta_{\max}=10^{-5}$ reduces but does not eliminate this sensitivity, and remains less robust than $\delta=0.1/T$ despite comparable runtime. Based on these results, we use $\delta=0.1/T$ with $\delta_{\max}=10^{-3}$, $\delta_{\min}=10^{-7}$ as our default configuration.

\subsection{Ablation on the Growth Factor}
\label{sec:ablation-growth-factor}

We next examine the effect of the growth factor $\eta$, which controls how much the expansion vector size increases at each iteration. The parameter introduces a trade-off: small $\eta$ values grow the subspace slowly, reducing the cost of each iteration but requiring more iterations to converge, whereas large $\eta$ values expand the subspace more aggressively, reducing the number of iterations at the expense of more expensive iterations. At $\eta=1.2$, the method reaches its convergence criterion in an average of 40 iterations and remains fast because each expansion vector stays small. However, this comes at the cost of accuracy, as chemical accuracy is not consistently reached across the dataset. In contrast, $\eta=3.0$ reliably achieves high accuracy but requires substantially more computational effort, reducing the runtime advantage of truncated Davidson to only a marginal improvement over PySCF. Intermediate values provide the best balance between runtime and accuracy: both $\eta=1.5$ and $\eta=2.0$ remain well within chemical accuracy across the dataset, with $\eta=2.0$ providing a more conservative choice and $\eta=1.5$ offering faster convergence with comparable accuracy.

\begin{figure}[H]
    \centering
    \begin{subfigure}{0.48\linewidth}
        \centering
        \includegraphics[width=\linewidth]{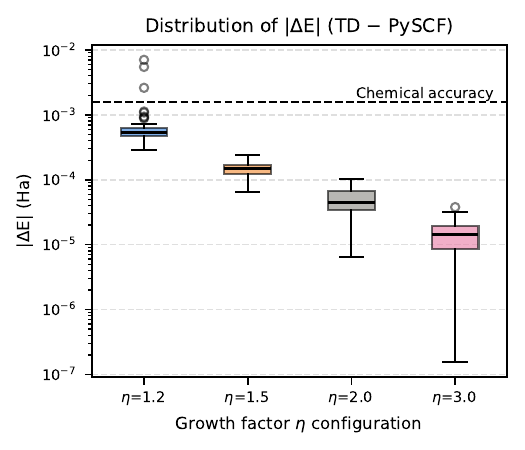}
        \label{fig:ablation-eta-energy}
    \end{subfigure}
    \hfill
    \begin{subfigure}{0.48\linewidth}
        \centering
        \includegraphics[width=\linewidth]{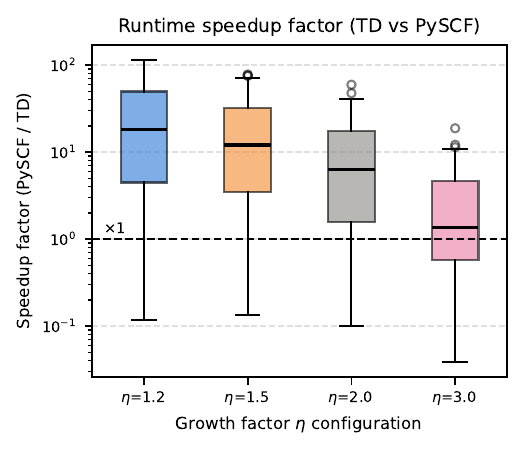}
        \label{fig:ablation-eta-speedup}
    \end{subfigure}
    \caption{Ablation of the growth factor $\eta \in \{1.2, 1.5, 2.0, 3.0\}$, showing the distribution of absolute energy errors $|\Delta E|$ relative to PySCF reference energies (left) and speedup relative to PySCF (right) across the benchmark set. Smaller $\eta$ values generally improve runtime at the expense of accuracy, whereas larger values improve accuracy with reduced speedup.}
    \label{fig:ablation-eta}
\end{figure}

\subsection{Multi-Root Comparison with PySCF, Using ARPACK as Reference}
\label{sec:multi-root-comparison}

We next benchmark the multi-root truncated Davidson solver against PySCF's Davidson implementation and ARPACK (via \texttt{scipy.sparse.linalg.eigsh}) by computing the three lowest eigenvalues (\texttt{NROOTS=3}) for 54 Hamiltonians with CI dimension below $2\times 10^7$. All three methods access the Hamiltonian exclusively through matrix-vector products, avoiding explicit matrix storage. PySCF is initialized identically to truncated Davidson, following standard practice, while ARPACK uses its default random-vector initialization. We use ARPACK as the accuracy reference because its implicitly restarted Lanczos iteration is generally more robust than Davidson-type methods to poor initial guesses and preconditioners, particularly for clustered or near-degenerate eigenvalues or when the Hamiltonian is not diagonally dominant. However, ARPACK is not expected to provide a runtime advantage in our matrix-free setting: Lanczos can benefit substantially from an explicit sparse-matrix representation, which we do not construct or store here. Truncated Davidson is run with \texttt{eps=1e-4}, \texttt{max\_iter=28}, \texttt{delta\_max=1e-3}, \texttt{delta\_min=1e-7}, \texttt{growth\_factor=1.5}, and \texttt{precomputed\_diag=True}. The iteration limit of 28 is an arbitrary cap chosen to keep runtimes manageable; a higher limit would allow the solver to run closer to convergence. We evaluate two configurations that differ only in the number of buffer roots: \texttt{n\_extra\_roots=0} and \texttt{n\_extra\_roots=3}. Buffer roots are additional eigenvectors retained alongside the target roots to improve convergence when eigenvalues are clustered or nearly degenerate.

\begin{figure}[H]
    \centering
    \includegraphics[width=0.5\linewidth]{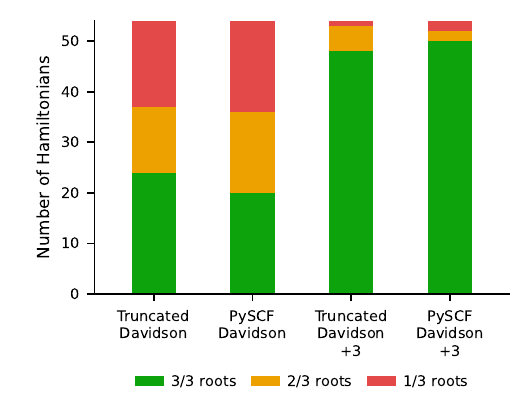}
    \caption{Convergence outcomes for the lowest three eigenvalues across 54 Hamiltonians, for truncated Davidson and PySCF Davidson, with and without three buffer roots. Bars are colored by the number of roots converged to within chemical accuracy of the ARPACK reference: all three (green), two of three (orange), or only the ground state (red). Both solvers benefit substantially from buffer roots, a well known characteristic of the Davidson method, and, up to a few edge cases, truncated Davidson's convergence behavior closely tracks that of PySCF Davidson.}
    \label{fig:multi-root-comparison}
\end{figure}

~\autoref{fig:multi-root-comparison} reports, for each Hamiltonian, the number of the three target roots that converge to within chemical accuracy of the ARPACK reference: all three (3/3), two (2/3), or only the ground state (1/3). 

Without buffer roots, both solvers achieve full 3/3 convergence for only a minority of Hamiltonians, with the remaining cases split roughly evenly between partial (2/3) and ground state-only (1/3) convergence. In all cases, the ground state converges, consistent with its being the easiest root to resolve. Adding three buffer roots substantially improves convergence for both solvers, leaving only a handful of residual failures. These remaining failures are expected for Hamiltonians with clustered or near-degenerate eigenvalues, where even a modest buffer may not fully resolve the near-degenerate subspace. Across both configurations, truncated Davidson closely tracks the convergence behavior of PySCF Davidson. This agreement is expected because truncated Davidson uses the same underlying Davidson iteration as PySCF, differing primarily in the truncation of the expansion vector and, to a lesser extent, in the energy shift used in the preconditioner. It therefore retains the same convergence characteristics, including sensitivity to poor initialization and to clustered or near-degenerate eigenvalues. The remaining failures thus appear to arise primarily from the intrinsic limitations of Davidson-type methods rather than from the truncation itself.

\begin{figure}[H]
    \centering
    \includegraphics[width=0.5\linewidth]{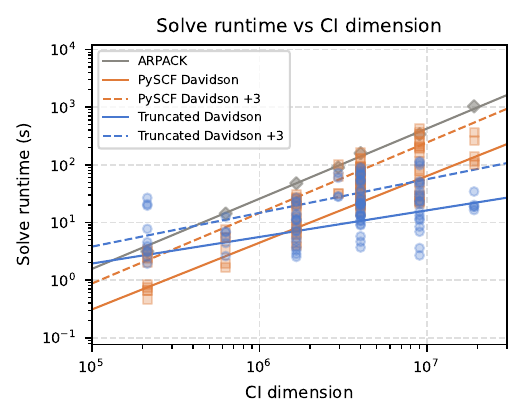}
    \caption{Solve runtime as a function of CI dimension for ARPACK, PySCF Davidson, and truncated Davidson. Note that "+3" indicates the use of 3 additional buffer roots. Dashed lines show power-law fits to each solver's scaling trend.  ARPACK, which serves as the accuracy reference, is much slower than either Davidson-based solver throughout. Truncated Davidson overtakes PySCF Davidson above a dimension of roughly $10^6$, with the advantage widening substantially past $10^7$.}
    \label{fig:d3_comparison_runtimes}
\end{figure}

We additionally compare the runtime of each solver as a function of CI dimension (~\autoref{fig:d3_comparison_runtimes}). ARPACK is consistently slower than both Davidson-based solvers across the full range, as expected. We use a tighter convergence tolerance ($\varepsilon = 10^{-8}$) than the two Davidson solvers, because its results serve as the accuracy reference in this comparison. A looser tolerance or smaller Krylov subspace could reduce ARPACK's runtime, but would compromise the reference accuracy. Consistent with our earlier single-root results (~\autoref{sec:runtime-comparison}), truncated Davidson without buffer roots becomes faster than PySCF Davidson above a CI dimension of roughly $10^6$, with the gap widening substantially past $10^7$. Extrapolating this trend, we expect the advantage to grow further at even larger CI dimensions. Adding three buffer roots increases the runtime of both Davidson solvers by roughly a factor of two, depending on CI dimension, consistent with simultaneously tracking six eigenpairs rather than three. Despite this additional cost, truncated Davidson with buffer roots remains faster than PySCF Davidson without buffer roots at large CI dimensions. Overall, the computational cost of truncated Davidson depends primarily on the sparsity of the Hamiltonian rather than the full CI dimension, unlike methods that rely on dense vectors whose size equals the CI dimension. This suggests favorable scaling to larger CI spaces.

\section{Empirical Comparison with the SHCI Method Implemented in DICE}\label{sec:exp_dice}

We evaluate our method on a dataset of 521 Hamiltonians with CI dimensions ranging from approximately $10^5$ to $10^{15}$, a superset of the 111 molecules from ~\autoref{sec:experiments} and a subset of the dataset of 760 molecules ~\cite{schuhmacher_molecular_2026}. The Hamiltonians are represented by their FCIDUMP files, consistent with the setup described in ~\autoref{sec:experiments}. We compare two solvers: the DICE implementation of semistochastic heat-bath configuration interaction (SHCI) and our truncated Davidson implementation.
Both solvers use \texttt{tol=1e-4} and \texttt{maxiter=100}. The truncated Davidson solver uses \texttt{delta\_max=1e-3}, \texttt{delta\_min=1e-7}, \texttt{growth\_factor=1.5}, \texttt{delta=0.1/T}, and \texttt{precomputed\_diag=False}. For large CI dimensions, these last two settings keep the memory footprint low: a growth factor of 1.5 makes the expansion vectors grow more slowly from one iteration to the next than a growth factor of 2.0 would, and setting \texttt{precomputed\_diag=False} computes the Hamiltonian diagonal on the fly instead of storing it in memory. For SHCI, we use a selection cutoff of $10^{-5}$ through the \texttt{solve\_hci} interface provided by the Qiskit add-on. Although this cutoff becomes too loose for the larger Hamiltonians, we keep it fixed across the dataset for consistency. In our setting, lowering the cutoff further caused the calculations for the largest systems to exceed the available memory. All experiments were performed on 32 CPU cores on a shared node with 2000GB of memory allocated to each job: truncated Davidson was run with 32 Numba threads and DICE was run with 32 MPI processes (\texttt{mpirun\_options="-n 32"}). 

\begin{figure}[H]
    \centering
    \begin{subfigure}{0.48\linewidth}
        \centering
        \includegraphics[width=\linewidth]{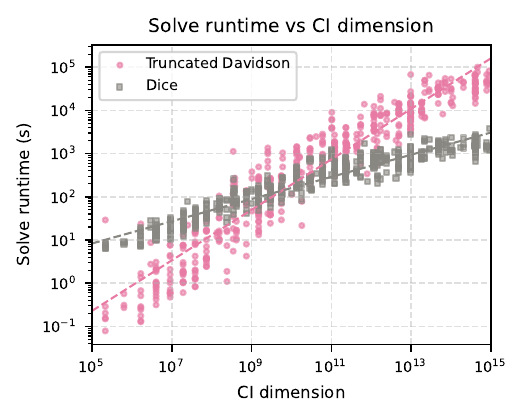}
        \label{fig:runtime_dice}
    \end{subfigure}
    \hfill
    \begin{subfigure}{0.48\linewidth}
        \centering
        \includegraphics[width=\linewidth]{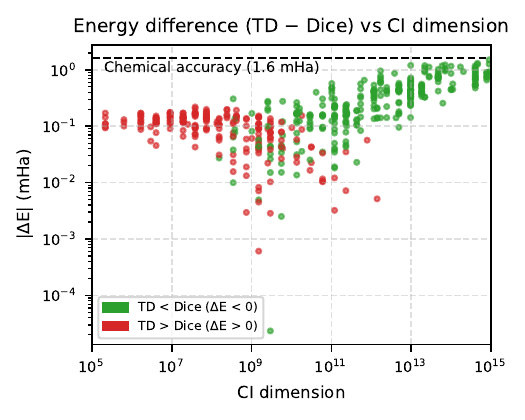}
        \label{fig:delta_energy_dice}
    \end{subfigure}
    \caption{Comparison of truncated Davidson and DICE across the benchmark set for the ground-state energy. \textit{Left:} solve runtime as a function of CI dimension. \textit{Right:} absolute energy difference between truncated Davidson (TD) and DICE. Truncated Davidson is faster for CI dimensions below $10^9$ and reaches lower energies at larger CI dimensions, where DICE is limited by its high memory footprint for diagonalizing the large selected-space Hamiltonian.}
    \label{fig:dice-comp}
\end{figure}

~\autoref{fig:dice-comp} compares truncated Davidson with DICE in terms of runtime and energy accuracy. For the energy comparison, points are shown in green when truncated Davidson reaches a lower energy than DICE, and in red when DICE reaches the lower energy. For CI dimensions below $10^9$, truncated Davidson is substantially faster than DICE, typically by an order of magnitude at $10^7-10^8$ determinants. Part of this difference may be attributed to additional computations performed by DICE and to the lower energies DICE reaches in this regime, which require more computational effort.  Between $10^9$ and $10^{11}$ determinants, the runtimes of the two solvers are comparable. For CI dimensions above $10^{11}$, truncated Davidson becomes slower than DICE, by about an order of magnitude at the largest dimensions, while it achieves lower energies, by up to 1 mHa. In this regime, DICE appears to struggle to reach the energies obtained by truncated Davidson. Lowering the SHCI selection cutoff could potentially improve DICE's energy accuracy, but this was not feasible within our available memory budget, as discussed above. Moreover, reducing the energy convergence tolerance to $10^{-5}$ did not lead to a noticeable improvement in the energies obtained by DICE. In contrast, truncated Davidson maintains a low memory footprint, allowing it to operate at these extreme CI dimensions. This highlights a key advantage of truncated Davidson: its memory requirements remain manageable even as the underlying CI space becomes extremely large.

\section{Application of Truncated Davidson to Quantum-generated Selected CI Spaces}

We evaluate the Python implementation of the truncated Davidson method against PySCF, using selected configuration interaction spaces from quantum hardware runs of SqDRIFT\cite{piccinelli2025quantum, sugisaki_hamiltonian_2025, kanno_quantum-selected_2026, mikkelsen_quantum-selected_2025} circuits. For this set of experiments, 521 molecules from the larger set of 760 Hamiltonians\cite{schuhmacher_molecular_2026} described in \autoref{app:dataset}, are used. Each Hamiltonian is represented by an FCIDUMP file containing the one- and two-electron integrals, as before. The SqDRIFT circuits were run on \emph{ibm\_aachen}, an IBM Heron r3 processor, with the following circuit parameters: \texttt{time}=[1.0,2.0,3.0], \texttt{number of randomizations}=500 and \texttt{number of groups}=15. The resulting selected configuration interaction spaces were used to diagonalize the Hamiltonians in the subspace of the valid bitstrings. Both solvers use the same SQD settings: \texttt{energy\_tol=1e-4}, \texttt{max\_dim=3165}, and \texttt{max\_iter=3}. Truncated Davidson additionally uses: \\ \texttt{delta\_min=1e-6}, \texttt{delta\_max=1e-3} and \texttt{growth\_factor=2.0}, with all other parameters at their default values. With \texttt{max\_dim}=3165 $\alpha$ and $\beta$ strings, each subspace contains at most $3165^2\approx 10^7$ determinants, drawn from full CI spaces of $10^5$ to $10^{15}$ determinants. The largest of these subspaces therefore reach the size commonly reported in the SQD literature, the range where truncated Davidson was faster than both PySCF and DICE in \autoref{sec:experiments} and \autoref{sec:exp_dice}

\begin{figure}[H]
    \centering
    \begin{subfigure}{0.32\linewidth}
        \centering
        \includegraphics[width=0.8\linewidth]{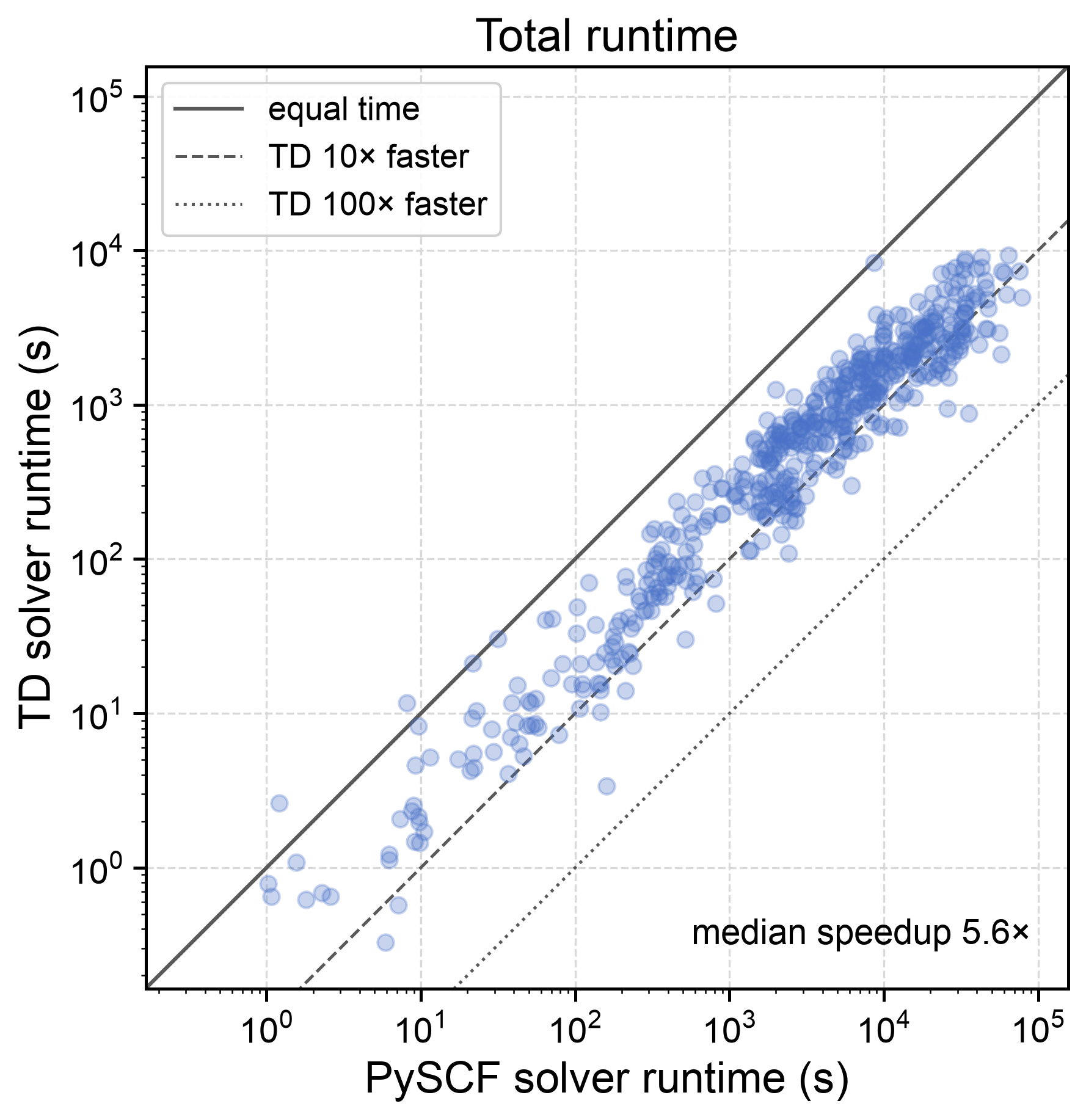}
        \label{fig:runtime_td_pyscf_sci_all}
    \end{subfigure}
    \hfill
    \begin{subfigure}{0.32\linewidth}
        \centering
        \includegraphics[width=0.8\linewidth]{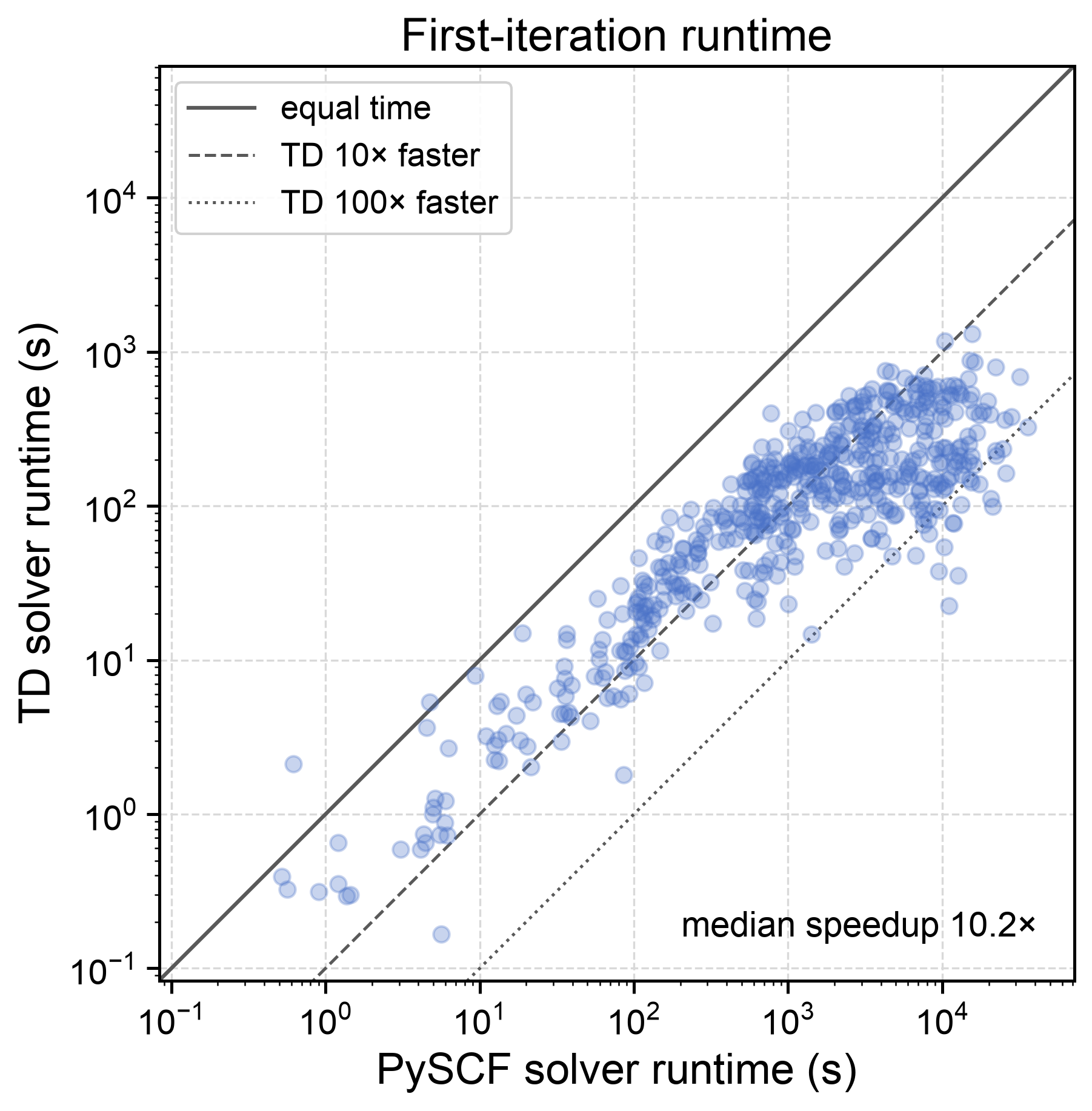}
        \label{fig:runtime_td_pyscf_sci_1iter}
    \end{subfigure}
    \hfill
    \begin{subfigure}{0.32\linewidth}
        \centering
        \includegraphics[width=0.98\linewidth]{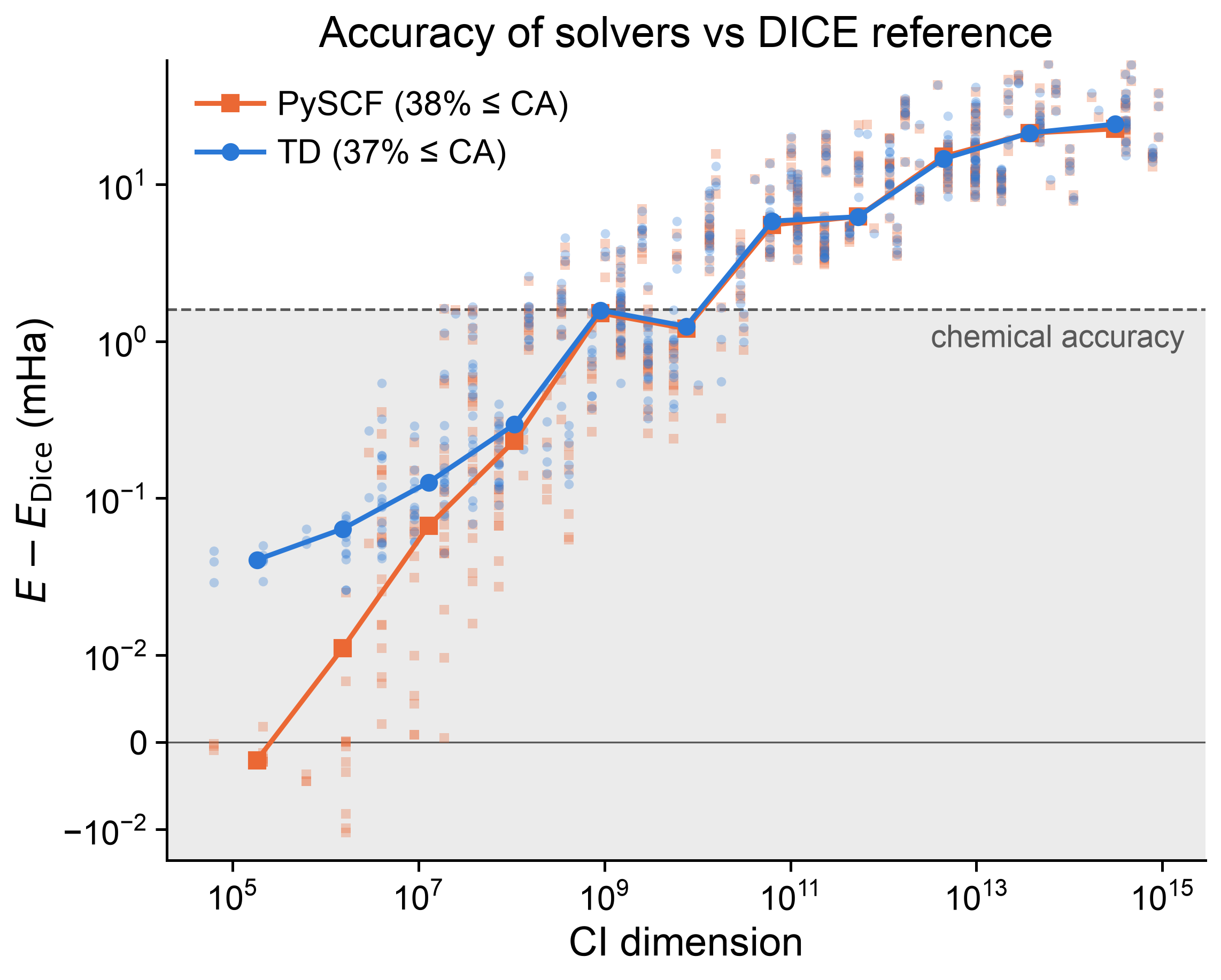}
        \label{fig:accuracy_td_pyscf_sci_1iter}
    \end{subfigure}
    \caption{Runtime and accuracy of PySCF and truncated Davidson with selected configuration interaction spaces from quantum hardware runs. \emph{Left:} Solve time across all iterations. \emph{Middle:} Solve time on the first iteration only, when the determinants are the same. Truncated Davidson is faster than PySCF for all but a few systems, with a median speedup of 5.6 times overall and 10.2 times in the first iteration. \emph{Right:} Ground-state energy relative to the SHCI (DICE) energy of \autoref{fig:dice-comp}, as a function of the full CI dimension. The two solvers give nearly identical energies, so the deviation from DICE reflects the sampled subspace rather than the solver.}
    \label{fig:td-pyscf-sci-runtime-comparison}
\end{figure}

\autoref{fig:td-pyscf-sci-runtime-comparison} compares the two solvers. Truncated Davidson is faster than PySCF for all but a few systems, with median speedups of 5.6 over all iterations and 10.2 in the first iteration. The first-iteration comparison isolates the solver, because both solvers diagonalize the same determinants; in later iterations, configuration recovery uses each solver's own solution, so the subspaces can differ. Over all iterations, the speedup for most systems lies between about 3 and 10 across the full range of runtimes. In the first iteration, it grows with the cost of the system: for systems that take PySCF more than a few thousand seconds, it is typically above 10 and reaches 100. The two solvers give nearly identical energies (\autoref{fig:td-pyscf-sci-runtime-comparison}, right). Their deviation from the SHCI energies of \autoref{sec:exp_dice}, which grows with the full CI dimension, therefore reflects the size of the sampled subspace rather than the solver.

\section{Conclusion}
\label{sec:conclusion}

We have presented a self-contained Python implementation of the truncated Davidson method, accelerated and parallelized with Numba, and extended the method to excited states through a multi-root formulation. The multi-root extension reproduces the convergence behavior of standard Davidson iteration, as shown by its close agreement with PySCF Davidson, while retaining the runtime and memory savings of truncation. Ground-state energies are within chemical accuracy of PySCF FCI for 111 molecules below $10^8$ determinants and of SHCI, as implemented in DICE, for all 521 molecules up to $10^{15}$. Truncated Davidson is faster than PySCF above about $10^6$ determinants, with the gap widening as the CI dimension grows. Compared with DICE, it is faster below $10^9$ determinants and comparable up to $10^{11}$. At the largest dimensions, it is slower than DICE but reaches lower energies, without the memory demands that prevented a tighter DICE selection cutoff. The solver also requires no specialized build procedure or Linux-specific dependencies.

These results identify the regime where truncated Davidson is most useful: between $10^7$ and $10^8$ determinants, it is faster than both PySCF and DICE. This is the subspace size commonly reported in the SQD literature, with subspaces of up to $10^8$ determinants drawn from determinant spaces as large as $10^{15}$\cite{robledo2025chemistry}. The hardware experiment confirms this. On the SqDRIFT subspaces of up to $\approx 10^7$ determinants sampled on an IBM quantum processor for 521 molecules, truncated Davidson was 5.6 times faster than PySCF over all iterations and 10.2 times faster in the first iteration (medians), with nearly identical energies. Because the solver forms neither the Hamiltonian nor dense vectors over the subspace, its memory use is set by the truncated vectors rather than by the subspace dimension. It is therefore well suited as the classical diagonalization step in SQD workflows, particularly when the subspace is diagonalized repeatedly, as in iterative configuration recovery. The $10^7-10^8$ range reflects the subspace sizes reported so far; with the optimizations outlined below, in particular a C++ backend and distributed-memory parallelism, this advantage could extend to larger subspaces. %

Beyond the present benchmark, truncated Davidson is expected to scale well to even larger CI dimensions, since its cost depends primarily on the sparsity of the Hamiltonian and of the working eigenvectors rather than on the CI dimension itself, whereas other methods require dense vectors sized to that dimension. Taken together, these results establish truncated Davidson as a practical classical solver for both ground- and excited-state electronic structure calculations in regimes where exact matrix–vector operations are expensive. Several directions remain for future work:

\begin{itemize}
\item \textbf{C++ implementation.} The current implementation relies on Numba for JIT compilation and multithreading. In a preliminary implementation, we have rewritten the Numba kernels as C++ extensions using pybind11. Although not yet thoroughly tested, these already show substantial runtime improvements. Beyond speed, a C++ backend would eliminate the JIT compilation overhead and make integration with existing quantum chemistry packages written in C++ easier.

\item \textbf{Distributed-memory parallelism.} Our multithreading exploits shared-memory
parallelism within a single node. Extending the method across nodes, for instance via MPI, would enable calculations whose CI spaces exceed the
memory capacity of a single node.

\item \textbf{Broader benchmarking.} We validate against PySCF’s Davidson solver and the SHCI implementation in DICE; a systematic comparison
with other state-of-the-art CI solvers remains to be carried out.

\end{itemize}

\section*{Acknowledgments}
D.G., F.Z. acknowledge the funding by NCCR Catalysis (grant number 225147), a National Centre of Competence in Research funded by the Swiss National Science Foundation. In addition, this work was supported by a grant from the Swiss National Supercomputing Centre (CSCS) under project ID PJ05 on the IBM Quantum Cloud.

\bibliographystyle{unsrt} \bibliography{apssamp}
\newpage

\appendix
\section{Dataset Generation -- NOON-Based Active-Space Selection}
\label{app:dataset}

The dataset\cite{schuhmacher_molecular_2026} comprises 760 molecules selected across a range of molecular classes to ensure broad chemical and structural diversity. For each of the 760 molecules in the dataset, specified by Cartesian coordinates in XYZ format, we constructed an active space using a natural-orbital-occupation-number (NOON)-based selection procedure. Starting from a restricted Hartree--Fock (RHF) reference, we computed the MP2 one-particle reduced density matrix and diagonalized it to obtain the corresponding MP2 natural orbitals and occupation numbers. For each orbital $i$, we defined a correlation distance as $d_i = \min(n_i, 2-n_i)$, where $n_i$ is the orbital occupation number. An orbital was included in the active space if $d_i > 0.02$. To ensure that the frontier orbitals were represented regardless of this threshold, we additionally enforced the inclusion of the HOMO and LUMO, together with the four orbitals immediately above the LUMO. If the resulting candidate set contained more than 60 orbitals, we reduced it to this maximum by removing the least-correlated orbitals, as determined by their $d_i$ values. Orbitals were removed symmetrically from the occupied and virtual manifolds, while orbitals explicitly included by the HOMO/LUMO rule were exempt from removal. The final set of orbitals was then used to construct the active-space one- and two-electron integrals, which were stored in FCIDUMP format for each molecule in the dataset.

\section{Energy-Shift Strategies in the Davidson Preconditioner}
\label{app:energy-shift}

In the Davidson algorithm, each iteration updates a residual vector $dx$ using a diagonal preconditioner of the form
\begin{equation}
dx_i \leftarrow \frac{dx_i}{D_{ii} - (e - \epsilon)},
\label{eq:davidson-precond}
\end{equation}
where $D$ denotes the diagonal of the Hamiltonian, $e$ is an energy shift, and $\epsilon$ is a small level-shift constant (default $10^{-3}$) introduced for numerical stability. To prevent numerical instabilities, entries of the shifted diagonal with magnitude below $10^{-8}$ are clamped to $10^{-8}$ before division. The energy $e$ provides an approximation to the eigenvalue associated with the root being targeted.

Ideally, the preconditioner for root $k$ should use the corresponding eigenvalue estimate $e_k$. In this case, the Davidson correction approximates the equation $(H-e_k)t=-r_k$, where $r_k$ is the residual for root $k$. Thus, each root is corrected using its own energy estimate. In practice, several choices of energy shift are possible. We consider three modes: \texttt{ground}, which is the default in PySCF and uses the current estimate of the ground-state energy $E_0$ as a common shift for all roots; \texttt{active}, which uses the energy of the last converged root; and \texttt{per\_root}, which uses the Ritz value of each individual root as its shift. The \texttt{ground} choice is more conservative and can be advantageous when the initial subspace provides a poor approximation to the target eigenstates; it is also the strategy used by the standard PySCF implementation.

To assess the effect of these energy-shift choices, we implemented a standalone version of the PySCF Davidson eigensolver with three configurable \texttt{shift\_mode} options. All three modes were benchmarked on a subset of 42 small Hamiltonians using identical solver settings: \texttt{tol=1e-4}, \texttt{nroots=n\_req}, \texttt{max\_cycle=100}, and \texttt{max\_space=100}. For each molecule, three roots were requested together with three additional buffer roots. The results are summarized in Table~\ref{tab:shift-mode-summary}.

\begin{table}[htbp]
\centering
\begin{subtable}{0.4\textwidth}
\centering
\caption{Convergence cost}
\label{tab:shift-mode-cost}
\begin{tabular*}{\textwidth}{l@{\extracolsep{3mm}}cc}
\toprule
 & $n_{\mathrm{matvec}}$ [IQR] & time (s) [IQR]\\
\midrule
ground   & 57 [50--72] & 23.1 [3.7--46.6] \\
active   & 54 [48--64] & 21.2 [3.5--47.8] \\
per\_root & 47 [43--59] & 18.7 [3.2--41.0] \\
\bottomrule
\end{tabular*}
\end{subtable}
\hfill
\begin{subtable}{0.52\textwidth}
\centering
\caption{Accuracy}
\label{tab:shift-mode-accuracy}
\begin{tabular*}{\textwidth}{l@{\extracolsep{5mm}}cc}
\toprule
 & success rate [95\% CI] & max $|dE|$ [max] \\
\midrule
ground   & 95\% [90--98\%] & 0.02 mHa [26.5] \\
active   & 95\% [90--98\%] & 0.01 mHa [26.5] \\
per\_root & 95\% [90--98\%] & 0.01 mHa [26.5] \\
\bottomrule
\end{tabular*}
\end{subtable}
\caption{Comparison of energy-shift modes for the Davidson preconditioner on the 42-Hamiltonian set. ARPACK is used as the reference solution.}
\label{tab:shift-mode-summary}
\end{table}

The statistics reported in Table~\ref{tab:shift-mode-summary} are defined as follows. Unless otherwise specified, the unbracketed values are medians over the 42 molecules. The $n_{\mathrm{matvec}}$ [IQR] column reports the median number of matrix-vector products, with the interquartile range (25th--75th percentile) given in brackets; the time (s) [IQR] column follows the same convention for wall-clock time. The success rate [95\% CI] is instead computed by pooling all requested roots across all molecules and reporting the fraction whose energies fall within chemical accuracy of the ARPACK reference. The bracketed interval is the corresponding 95\% Wilson score confidence interval. Finally, max $|dE|$ (mHa) [max] reports the median, over molecules, of the largest root-wise energy error relative to ARPACK, while the bracketed value is the single largest error observed across the entire benchmark, also in mHa. As shown in Table~\ref{tab:shift-mode-summary}, the \texttt{per\_root} shift mode requires fewer matrix-vector products and less wall-clock time than either \texttt{ground} or \texttt{active}, while maintaining the same success rate and comparable worst-case energy errors. Thus, for this subset of Hamiltonians, the improved convergence efficiency does not come at the expense of chemical accuracy. Based on these results, \texttt{per\_root} was selected as the default energy-shift strategy in the multi-root truncated Davidson solver.

\end{document}